\documentclass[%
reprint,
superscriptaddress,
noeprint,
amsmath,amssymb,
aps, pra,
]{revtex4-2}

\usepackage{graphicx}%
\usepackage{dcolumn}%
\usepackage{bm}%
\usepackage{braket}
\usepackage{xspace}
\usepackage{mathtools}

\usepackage{siunitx}
\DeclareSIUnit\bohr{\text {\ensuremath {a}}_{0}}
\DeclareSIUnit\gauss{\text{G}}
\usepackage{placeins}
\usepackage{xcolor}

\usepackage{hyperref}%

\usepackage{marginnote}

\newcommand{\mb}{m_{\text{bath}}}
\newcommand{\Mi}{M_{\text{imp}}}

\newcommand{\Cs}{$^{133}$Cs\xspace}
\newcommand{\Li}{$^6$Li\xspace}

\begin{document}

\preprint{APS/123-QED}

\title{The heavy Fermi polaron II:\\injection and ejection spectroscopy}

\author{Tobias Krom}%
\thanks{These authors contributed equally to this work.}
\author{Michael Rautenberg}
\thanks{These authors contributed equally to this work.}
\affiliation{%
 Physikalisches Institut, Universität Heidelberg, 69120 Heidelberg, Germany
}%
\author{Eugen Dizer}
\author{Olivier Bleu}
\affiliation{
 Institut für Theoretische Physik, Universität Heidelberg, 69120 Heidelberg, Germany
}%
\author{Eleonora Lippi}
\thanks{present address: Department of Physics and Research Center OPTIMAS, RPTU University Kaiserslautern-Landau, 67663 Kaiserslautern, Germany}
\affiliation{%
 Physikalisches Institut, Universität Heidelberg, 69120 Heidelberg, Germany
}%
\author{Tilman Enss}
\author{Richard Schmidt}
\author{Manfred Salmhofer}
\affiliation{
 Institut für Theoretische Physik, Universität Heidelberg, 69120 Heidelberg, Germany
}%

\author{Lauriane Chomaz}
\author{Matthias Weidemüller}%
\email{weidemueller@uni-heidelberg.de}
\affiliation{%
 Physikalisches Institut, Universität Heidelberg, 69120 Heidelberg, Germany
}%

\date{\today}%

\begin{abstract}
We present a direct comparison of injection and ejection spectroscopy of $^{133}$Cs impurities immersed in a quantum-degenerate gas of fermionic $^6$Li atoms. %
By tuning impurity-bath interactions using a magnetic Feshbach resonance, we measure the spectral function of the resulting heavy Fermi polaron for various interaction strengths, including unitarity. Comparison with different many-body theories shows that the functional determinant approach and the variational Chevy ansatz are nearly indistinguishable under the experimental conditions, and both agree well with the measured spectra. A more detailed analysis of the ejection spectra reveals small deviations from theory that might indicate the polaron-to-molaron crossover. 
Realized with the heaviest impurity-to-bath mass ratio available in ultracold alkali-atom mixtures, these measurements provide a benchmark for Fermi polaron theories.
\end{abstract}

\maketitle

\section{Introduction}
\begin{figure*}[!htb]
    \centering
    \includegraphics[width=\linewidth]{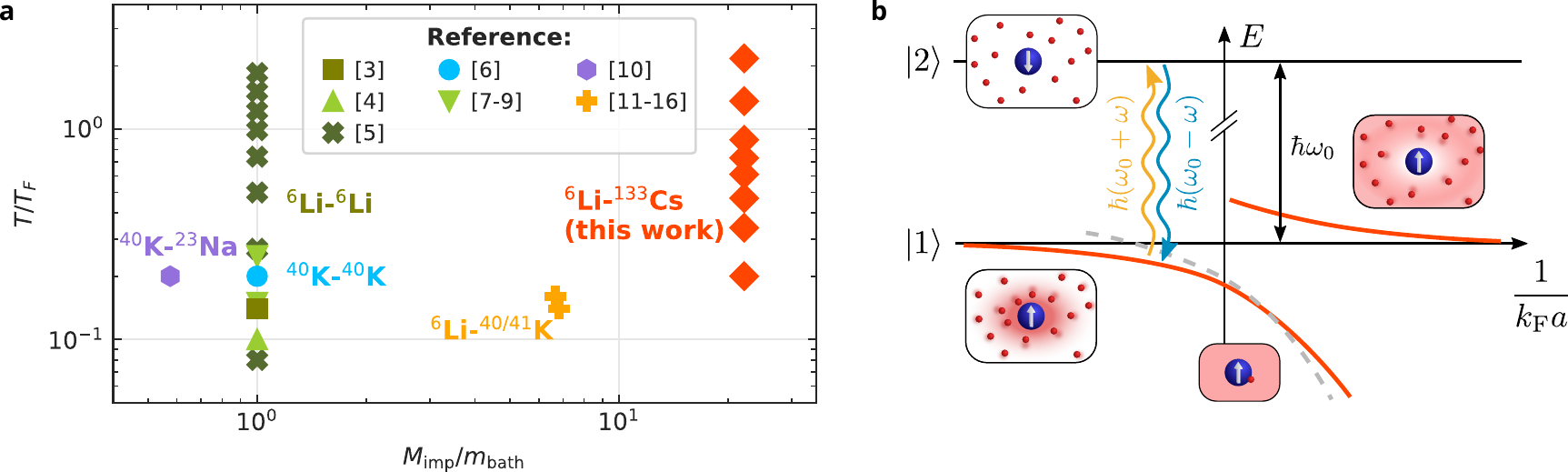}
    \caption{Overview of Fermi polarons realized in cold atom experiments (\textbf{a}). 
    We show green markers, if the experiments are performed with \Li \cite{Schirotzek2009_Observation, Scazza2017_Repulsive, Yan2019_Boiling, Vivanco2025_strongly, Chen2026_Emergence, Huang2026_KuboThermalization}, blue markers if $^{40}$K is used \cite{Ness2020_Observation} and orange markers for \Li-K mixtures \cite{Kohstall2012_Metastability, Cetina2015_Decoherence, Cetina2016_Ultrafast, Fritsche2021_Stability, Baroni2024_Mediated, Hennebichler2026_moving}. This work is indicated by red markers.    
    Only experiments in three-dimensional bulk gases are shown, yet there are additional experiments in the few-body limit (e.g. \cite{Wenz2013_Few}), in reduced dimensions \cite{Massignan2026_Polarons}, and studies in which polarons were not the primary subject, e.g. \cite{Nascimbene2010_Exploring, Navon2010_Equation}, all of which are performed in equal-mass systems.
    Schematic illustration of the spectroscopy protocols (\textbf{b}). In injection spectroscopy, atoms are transferred from the non-interacting reference state Cs$\ket{2}$ to Cs$\ket{1}$ (blue arrow), which features tunable interactions with the surrounding bath, parametrized by the interaction parameter $1/(k_\mathrm{F}a)$. The complementary ejection protocol transfers the impurity from the interacting state Cs$\ket{1}$ to Cs$\ket{2}$ (orange arrow). Energies are expressed as the detuning $\hbar \omega$ from the bare Cs transition $\hbar \omega_0$. In the interacting state, the impurity can either form an attractive polaron (bottom-left illustration) or repulsive polaron (top-right illustration), with their energies indicated by the red lines. Depending on the interaction parameter, the ground state of the system is either the attractive polaron or the molaron, a dressed two-body bound state of one bath atom and the impurity (gray dashed line, bottom illustration). 
    }
    \label{fig:overview}
\end{figure*}

A single impurity immersed in an otherwise non-interacting Fermi sea constitutes one of the simplest realizations of a strongly interacting quantum many-body system. This so-called Fermi polaron describes the impurity as a quasiparticle whose properties are renormalized by interactions with the surrounding fermions \cite{Landau1933_Uber,Landau1948_EFFECTIVE}. Owing to its conceptual simplicity and broad relevance, the Fermi polaron has become a benchmark system for many-body theories. Since the first observation of the Fermi polaron in an ultracold atom system \cite{Schirotzek2009_Observation} it has been realized in several experiments, yet mainly restricted to setups where the mass of the bath atoms $\mb$ and the impurity atom $\Mi$ are equal \cite{Schirotzek2009_Observation, Scazza2017_Repulsive, Yan2019_Boiling, Ness2020_Observation, Vivanco2025_strongly, Chen2026_Emergence, Huang2026_KuboThermalization}  (see Fig.~\ref{fig:overview}a). 
Beyond that, a minority component of $^{23}$Na atoms in a fermionic $^{40}$K bath was studied in Ref.~\cite{Duda2023_Transition} and 
the regime of heavy polarons was investigated by the Grimm group using \Li-K mixtures with $\Mi/\mb\approx 7$ \cite{Kohstall2012_Metastability, Cetina2015_Decoherence, Cetina2016_Ultrafast, Fritsche2021_Stability, Baroni2024_Mediated, Hennebichler2026_moving}. %

In this work, we extend the study of Fermi polarons to significantly heavier impurities using \Cs impurities immersed in a quantum-degenerate fermionic \Li bath. This realizes the heaviest Fermi polaron accessible in a stable alkali-atom system with a mass ratio of $\Mi/\mb \approx 22$. With that, we explore the conceptually interesting regime close to the breakdown of Fermi liquid theory that is expected for infinitely heavy, i.e. static, impurities \cite{Anderson1967_Infrared, Nozieres1969_Singularities}. 
By measuring both the thermal equilibrium state and the excitation spectrum via ejection and injection spectroscopy, respectively, we provide a comprehensive benchmark for current theories. Specifically, we investigate whether the finite mobility of the heavy Fermi polaron must be taken into account.

This benchmark is particularly valuable because no existing polaron theory provides a unified description across the full parameter range, such that reliable calculations are restricted to specific limiting regimes. %
A prominent example is the \textit{Chevy ansatz}~\cite{Chevy2006_Universal}, a variational ansatz that truncates the Hilbert space to single particle-hole excitations of the Fermi sea. Even though this theory was originally developed for zero temperature, finite-temperature effects can be included in the model \cite{Liu2019_Variational, Hu2022_Fermi}. %
The Chevy ansatz has been proven highly successful for equal-mass systems \cite{Ness2020_Observation, Scazza2017_Repulsive, Vlietinck2013_Quasiparticle}%
. But since the energy cost of a polaron system to create a particle-hole excitation scales inversely with the impurity mass%
, this approximate ansatz is expected to break down for heavy impurities \cite{Schmidt2018_Universal}%
. Conversely, in the limit of an infinitely heavy impurity, the problem is exactly solvable at arbitrary Fermi-sea temperatures through its representation as a determinant over the single-particle scattering states of the impurity potential, commonly known as the functional determinant approach (\textit{FDA}) \cite{Knap2012_TimeDependent, Schmidt2018_Universal, Wang2023_Functional, Drescher2024_Bosonic}. In the zero-temperature limit, the FDA captures the vanishing overlap of the interacting many-body state with a non-interacting impurity on top of the Fermi sea, which is referred to as Anderson orthogonality catastrophe \cite{Anderson1967_Infrared, Nozieres1969_Singularities}. Increasing temperature extends the range of applicability of the theories towards different mass ratios in the sense that temperature masks the effects of additional particle-hole excitations and recoil for the variational Chevy ansatz and FDA, respectively 
\cite{Liu2019_Variational, Etrych2025_Fate}%
. Recently, the so-called \textit{mass-gap} theory generalized the FDA approach towards finite mass ratios \cite{Chen2025_MassGap,Ramos2026_MassGapFDA}. It predicts an energy gap $\Delta_M/E_F=2\mb/\Mi$ that regularizes the low-energy excitations associated with the Anderson orthogonality catastrophe, where $E_\mathrm{F}$ is the Fermi energy. 
This model was originally developed for  $T=0$. While preparing this manuscript, we became aware of a recent work extending it to finite temperature \cite{Gong2026_FiniteTMassGap}.

In addition to forming a polaron, the impurity can form a dimer with one bath atom. This dimer state is again dressed by excitations of the Fermi sea, as experimentally observed in \cite{Ness2020_Observation}. While the Chevy ansatz and the mass-gap theory can describe this so-called molaron, it is conceptually the same object as a polaron for an infinitely heavy impurity \cite{Chen2025_MassGap}, such as considered in FDA. The interaction at which the molaron becomes the ground state depends on the mass ratio and is a characteristic quantity for comparing different theoretical models.

In this work, we investigate two complementary spectroscopy protocols, as illustrated in Fig.~\ref{fig:overview}b, and compare the resulting spectra with predictions from the Chevy ansatz, the FDA, and mass-gap calculations. The \textit{injection} protocol probes both the ground and excited states by transferring the impurities from a non-interacting reference state to a state with strong impurity--bath interactions (blue arrow). In the \textit{ejection} protocol, the system is prepared in its interacting thermal equilibrium state and transferred to the reference state (orange arrow). %
This work provides a comprehensive experimental comparison of injection and ejection spectral functions of a Fermi polaron obtained from one ultracold atom setup. In an accompanying Letter \cite{KromRautenberg2026_thermo} we outline that this can be used to demonstrate the Tasaki--Crooks fluctuation theorem \cite{Tasaki2000_Jarzynski, Heyl2012_Crooks} and to extract the polaron free energy \cite{Liu2020_RadioFrequency, Liu2020_Theory}.

In our experiment, finite-range effects can be neglected due to the broad Feshbach resonance, while the availability of a non-interacting reference state further simplifies the comparison with theory.
The present study is based on the apparatus described in detail in \cite{KromRautenberg2026_exp}, and focuses on extracting the Fermi-polaron spectral function from the measured spectroscopic response.

This paper is organized as follows. In Sec.~\ref{sec:experiment}, we summarize the experimental protocols to perform the injection and ejection spectroscopy, and in Sec.~\ref{sec:extraction} we discuss the extraction of spectral functions. In Sec.~\ref{sec:Spectroscopy_results}, we compare the experimental spectral functions to theory predictions. In Sec.~\ref{sec:boiling}, we investigate the Fermi polaron as a function of temperature at unitarity using ejection spectroscopy. In Sec.~\ref{sec:Conclusion}, we summarize our findings.

\section{Experimental setting} \label{sec:experiment}

\begin{figure}
    \centering
    \includegraphics[width=\linewidth]{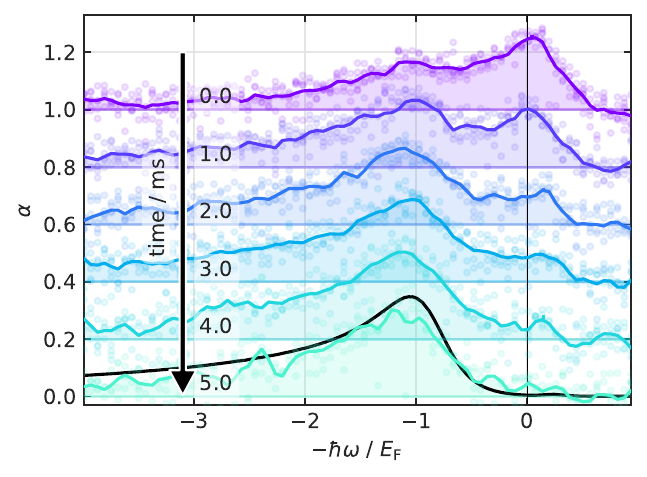}
    \caption{Polaron relaxation to its thermal equilibrium  state. Several ejection spectra are shown for different waiting times of the impurities in their strongly interacting state with the bath, recorded at $1/(k_\mathrm{F}a) = \num{0.48(5)}$ with $T/T_\mathrm{F} = \num{0.19(3)}$. The spectra are shown with an offset for better representation. For comparison, the FDA ejection prediction is displayed as a black line. Note that the required waiting times are significantly longer than the Fermi time $\tau_\mathrm{F} \equiv  \hbar/E_\mathrm{F} = \SI{4.9(6)}{\micro \second}$.
    }
    \label{fig:relaxation}
\end{figure}

To study heavy Fermi polarons, we prepare a sample of less than \num{1e3} \Cs impurities in a degenerate Fermi gas of around \num{1.8e5} spin-polarized \Li \cite{KromRautenberg2026_exp}. Since the Cs cloud occupies a smaller volume than the surrounding Li cloud, both of which are approximately spherical, the impurities probe an almost homogeneous region of the Fermi gas with a local Fermi energy of $E_\mathrm{F} = h \times \SI{32(4)}{\kilo\hertz} = k_\mathrm{B} \times \SI{1.5(2)}{\micro\kelvin}$ (\textit{cf.} Appendix~\ref{appendix:finite_cloud_size}). The peak-density ratio results in $n_{0,\mathrm{Li}}/n_{0,\mathrm{Cs}} \approx 8$, justifying the impurity picture \cite{Baroni2024_Mediated, Cetina2016_Ultrafast, Schirotzek2009_Observation, Scazza2017_Repulsive}%
. The impurities are thermalized with the fermionic bath at a reduced temperature of $T/T_\mathrm{F} = \num{0.19(3)}$. These parameters are used for the measurements in Sec.~\ref{sec:extraction} and~\ref{sec:Spectroscopy_results}. The experimental parameters for the measurements in Sec.~\ref{sec:boiling} are presented in Appendix~\ref{appendix:methods_temp_tuning}.

For \textit{injection} spectroscopy, the impurities are prepared in the Cs$\ket{2}$ state, which is almost non-interacting with the Li$\ket{2}$ state \footnote{internal states of Li and Cs are labeled according to their energy at finite magnetic fields, starting with the lowest energy state $\ket{1}$}. Subsequently, optical Raman spectroscopy is used to drive the impurities to the Cs$\ket{1}$ state, featuring tunable interactions with the surrounding bath provided by a magnetic Feshbach resonance close to $\SI{888.6}{\gauss}$. The Raman spectroscopy is set up to not transfer any relative momentum, equivalent to traditional radio-frequency spectroscopy. 

For \textit{ejection} spectroscopy, a short pulse initializes the impurities in the strongly interacting state. After a controlled waiting time, spectroscopy is performed by driving the impurities back to the non-interacting state. This waiting time needs to be long enough for the system to relax into its thermal equilibrium state, and is experimentally optimized by increasing it until the resulting spectra do not change anymore, as exemplified in Fig.~\ref{fig:relaxation}. %
This demonstrates that the presented ejection spectra indeed describe the thermal equilibrium state of the heavy Fermi polaron. It is noteworthy that the required waiting times are comparable to the lifetime of the repulsive polaron \footnote{We estimate the lifetime of the repulsive polaron by calculating the three-body recombination rate of a bare impurity with two bath fermions, following Refs.~\cite{Petrov2003,Scazza2017_Repulsive}. This approach was found to be consistent with experimental observations~\cite{Kohstall2012_Metastability,Scazza2017_Repulsive}.}.

We use Blackman-shaped pulses for injection and ejection spectroscopy to suppress the spectral side lobes of square pulses \cite{Blackman1958_Measurement, Weisstein_Blackman, Steck2007_Quantum}. The peak intensity is characterized by the bare Rabi frequency $\Omega_0$ between the two Cs states in the absence of Li. %
At $T/T_\mathrm{F}= \num{0.19(3)}$, we use $\Omega_0 = 2\pi \times \SI{3.2}{\kilo\hertz}$ for injection and increase $\Omega_0$ for ejection from $2\pi \times \SI{4.2}{\kilo\hertz}$ at small $1/(k_\mathrm{F}a)$ to $2\pi \times \SI{12.8}{\kilo\hertz}$ at large $1/(k_\mathrm{F}a)$, where the pulse lengths are  $\tau = \SI{372}{\micro \second}$  for injection and  $\tau = \SI{230}{\micro \second}$ for ejection. At higher temperatures, we use  $\Omega_0 = 2\pi \times \SI{3.3}{\kilo\hertz}$ and $\tau = \SI{428}{\micro\second}$ for both methods.
Subsequently, we measure the populations $N_1$ and $N_2$ of Cs (where $N_i$ is the number of atoms in state Cs$\ket{i}$) to compute the transferred fraction $\alpha = N_f/(N_1+N_2)$, where Cs$\ket{f}$ is the final state after spectroscopy \textit{i.e.} $\ket{f}=\ket{1}$ ($\ket{f}=\ket{2}$) for injection (ejection). For more details see Ref.~\cite{KromRautenberg2026_exp}.

\section{Extraction of the spectral function}
\label{sec:extraction}

\begin{figure}[b]
    \centering
    \includegraphics[width=\linewidth]{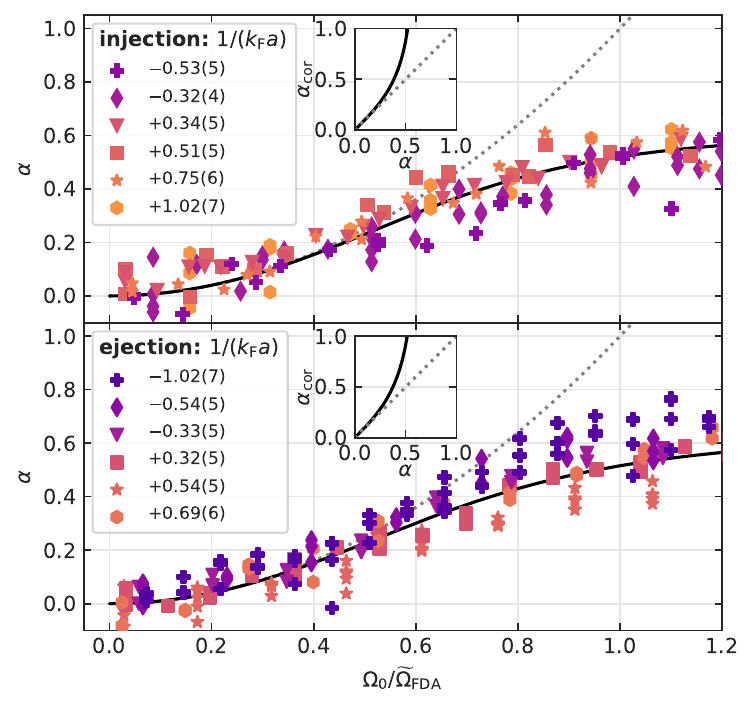}
    \caption{Spectroscopic response at the polaron peak as a function of drive strength $\Omega_0$. The transferred fraction of Cs is shown for several interaction strengths for injection (upper panel) and ejection (lower panel) spectroscopy, where $T/T_\mathrm{F}=\num{0.19(3)}$. Each data point corresponds to one individual measurement. To account for the interaction dependence, we rescale the drive strength according to the FDA theory predictions using $\widetilde{\Omega}_\mathrm{FDA}$ as explained in the main text. The measured results are fitted by a heuristic saturation function (black line), while the FDA prediction is shown as a gray dotted line. In the insets we present the resulting desaturation functions Eq.~\eqref{eq:cor_fct}.}
    \label{fig:linres}
\end{figure}

The theoretical models considered here predict the spectral function $I(\hbar \omega)$ of the Fermi polaron %
in linear response theory 
using Fermi's golden rule (FGR) and therefore assume that the spectroscopic probe constitutes a weak perturbation \cite{Liu2020_Theory}. Since the experiment directly measures the transferred fraction $\alpha$, rather than the spectral function itself, a conversion between these quantities is necessary for comparison with theory. At the same time, increasing the probe strength improves the experimental signal but eventually compromises the validity of %
linear response theory 
\cite{Chen2026_Emergence}. To convert $\alpha$ into $I$, we therefore develop a heuristic model for probe strengths slightly exceeding the weak-coupling regime.

\begin{figure*}[bht]
    \centering
    \includegraphics[width=1\linewidth]{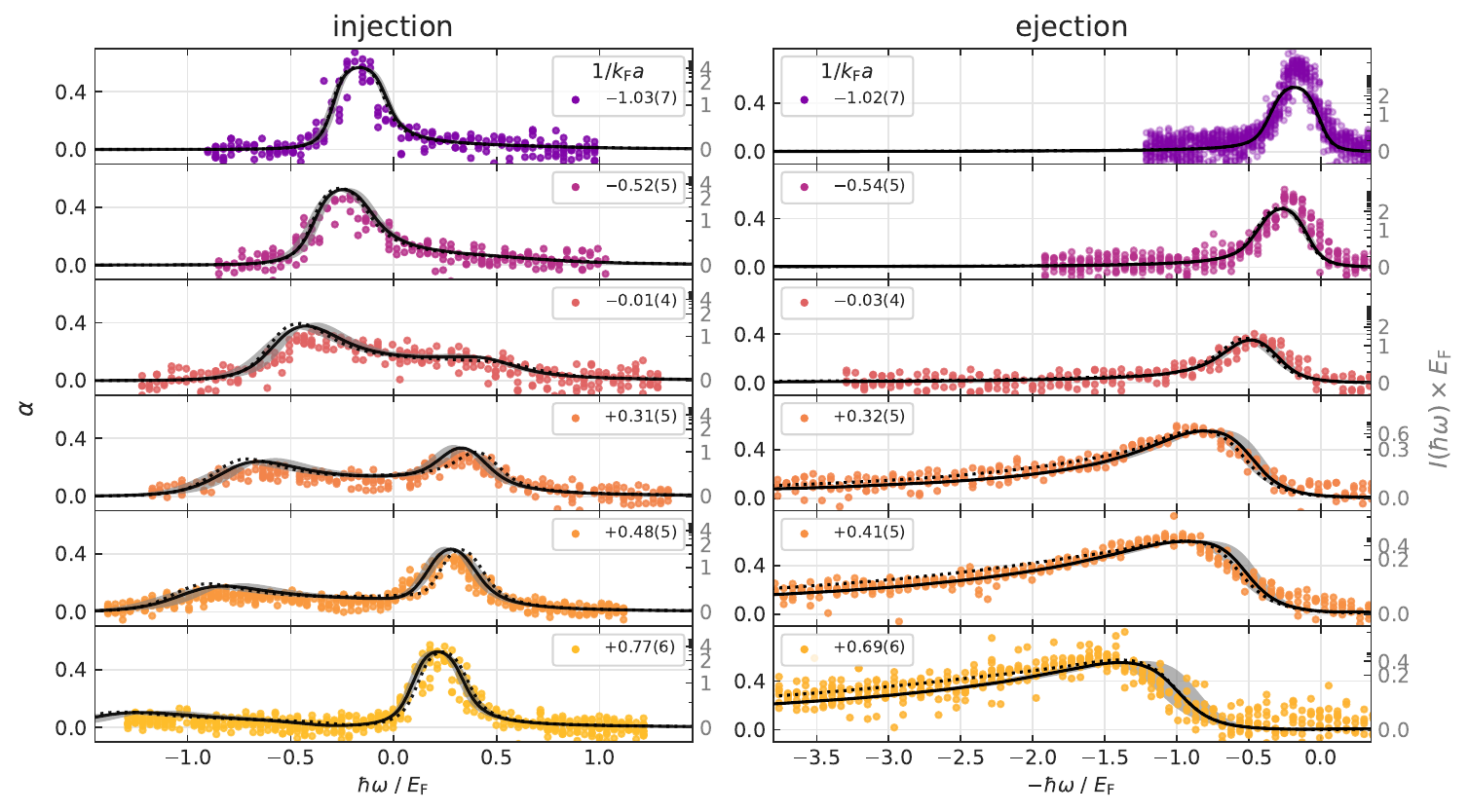}
    \caption{Injection and ejection spectroscopy of the heavy Fermi polaron at $T/T_\mathrm{F} = \num{0.19(3)}$. Shown are the measured spectra (colored dots) for several interaction strengths, where each marker represents a single experimental realization. The measured transferred fractions $\alpha$ are transformed into spectral functions $I$ as explained in the main text (secondary $y$-axis). The findings are compared to FDA (solid line) and Chevy ansatz (dotted) predictions at $T=0.2\,T_\mathrm{F}$. The gray band around the FDA predictions represents the family of theoretical curves obtained for different values of the Fermi energy $E_\mathrm{F}$ within the experimental uncertainties. The corresponding uncertainty should also be considered for the Chevy ansatz predictions, but is not shown for clarity.
    }
    \label{fig:injectioin_ejection}
\end{figure*}

Assuming FGR, the transferred fraction is given by the convolution of the spectral function $I$ %
with the probe function $S_\tau$~\cite{Chen2026_Emergence}
\begin{align}
    \alpha(\omega,\tau) = \hbar\Omega_0^2 \int_{-\infty}^{+\infty} \frac{\mathrm{d}\omega'}{4} I(\hbar \omega') S_\tau(\omega-\omega') \quad .
    \label{eq:trans_frac}
\end{align}
The probe function is the squared modulus of the Fourier transformation of the temporal envelope of the spectroscopy pulse with the pulse duration $\tau$. 

At any fixed interaction strength and pulse duration, weak perturbations imply a characteristic quadratic dependence of the transferred fraction on the drive strength $\Omega_0$, see Eq.~\eqref{eq:trans_frac}. To test this, we fix the probe frequency to the polaron peak and measure the transferred fraction as a function of $\Omega_0$. Fig.~\ref{fig:linres} shows the results for a representative selection of the interspecies interaction parameter $1/(k_\mathrm{F}a)$ (additional data are given in Appendix~\ref{appendix:saturation_correction}). To account for the interaction dependence of the transferred fraction, we evaluate Eq.~\eqref{eq:trans_frac}, yielding $\alpha_\mathrm{FDA}$, using the prediction for the spectral function given by FDA theory and the corresponding pulse length. This defines $\widetilde{\Omega}_\mathrm{FDA} \coloneq \Omega_0/\sqrt{\alpha_\mathrm{FDA}}$. We find the same response for all interaction strengths and for both spectroscopic methods upon rescaling the drive strength by $\widetilde{\Omega}_\mathrm{FDA}$. Remarkably, this agreement is observed not only at low drive strengths, where it is expected from FGR, but also at higher drive strengths, where deviations from the quadratic behavior emerge and the response saturates at $\alpha \approx 0.6$.

In experiments, using a stronger drive than captured by the weak perturbation approximation improves the measured signal. Guided by the observation above, the measurements in Fig.~\ref{fig:linres} allow us to extract the spectral function according to Eq.~\eqref{eq:trans_frac} upon rescaling the transferred fraction by a heuristic desaturation function 
\begin{align}
    \alpha_{\mathrm{cor}}(\alpha) = \frac{\alpha}{(1-(\alpha/C_0)^{C_1})^{1/C_1}} \quad .
    \label{eq:cor_fct}
\end{align}
By least-squares optimizations on the data (black line in Fig.~\ref{fig:linres}), we determine the model parameters $C_0$ and $C_1$ (see Appendix \ref{appendix:saturation_correction}) that result in the desaturation function shown in the insets of Fig.~\ref{fig:linres}. 

With the use of the correction in Eq.~\eqref{eq:cor_fct}, the spectral function can be calculated assuming that the probe function $S_\tau$ is narrow compared to the spectral features. 
With Eq.~\eqref{eq:trans_frac}, we find
\begin{align}
    I(\hbar \omega) \; E_\mathrm{F}= \alpha_{\mathrm{cor}} \frac{4}{2\pi\xi} \frac{E_\mathrm{F}}{\hbar}\frac{1}{\Omega_0^2 \tau}
    \label{eq:spec_fct}
\end{align}
with $\xi = 1/\tau \times \int_{-\infty}^\infty \mathrm{d}\omega' /(2 \pi)\; S_\tau(\omega') \approx 0.3$ accounting for the Blackman-shaped pulse envelope.

In the following, we correct the theory using the desaturation function. Note that in the strongly interacting regime, where the spectral response is broad, this procedure leaves the results essentially unchanged since the transferred fraction remains small, $\alpha < 0.3$. Only far away from resonance or at higher $T/T_\mathrm{F}$, when the spectral function is peaked, the corrections become relevant.

\section{Spectroscopy results}
\label{sec:Spectroscopy_results}

The detailed understanding developed in the previous section provides the basis for a stringent comparison between the measured transferred fraction and theoretical predictions. In Fig.~\ref{fig:injectioin_ejection}, we present the measured transferred fraction for a representative selection of interaction strengths for both injection and ejection spectroscopy (further data are presented in Appendix~\ref{appendix:all_data}). 
Using Eq.~\eqref{eq:spec_fct}, the measured transferred fractions are converted into spectral functions, as indicated by the right vertical axes. 

In the injection spectra, the attractive ($\hbar \omega < 0$) and repulsive ($\hbar \omega > 0$) polaron branches are visible. At weak interactions, the spectra recover the bare Cs transition, and Fourier broadening due to the finite pulse length becomes dominant. In contrast, the ejection spectra show only the attractive polaron branch, with pronounced high-frequency tails. 

The measured data are compared with the finite-temperature predictions obtained from the FDA and the Chevy ansatz (solid and dotted lines, respectively; see Appendix~\ref{appendix:theory} and \ref{appendix:impurity_momentum}). These spectral functions are convolved with the probe function $S_\tau$ to account for the finite probe duration, \textit{cf.} Eq.~\eqref{eq:trans_frac}, before applying the heuristic saturation (inverse of Eq.~\eqref{eq:cor_fct}) to calculate the transferred fraction. 
Importantly, the predictions contain no free parameters 
\footnote{Even the agreement between the measured and predicted amplitudes at the polaron peak %
is non-trivial since
independent measurements are used to calibrate the heuristic saturation function. Furthermore, these calibrations consider averages over different interaction strengths.}. 
Effects of the finite spectral resolution associated with the probe duration become noticeable only for weak interactions. It is noteworthy that the theoretical predictions of the ejection spectral function $I_\mathrm{ej}$ and injection spectral function $I_\mathrm{inj}$ are inherently connected by $I_\mathrm{ej}(-\hbar \omega) = I_\mathrm{inj}(\hbar \omega) \; \mathrm{exp}[{\beta (\Delta F-\hbar \omega})]$, with $\Delta F$ the free energy difference between the interacting and the non-interacting equilibrium state \cite{Liu2020_RadioFrequency}.

For \textit{injection} spectroscopy, the measured data are in excellent agreement with the theoretical predictions within the experimental uncertainties (left panel of Fig.~\ref{fig:injectioin_ejection}). Both the peak positions and widths, as well as the full structure between the two polaron branches, are accurately reproduced. 
Similarly, the \textit{ejection} spectra are also well captured by both theoretical models, including the pronounced high-frequency tail (right panel of Fig.~\ref{fig:injectioin_ejection}).
The finite-temperature predictions from the FDA and Chevy ansatz are very similar. Residual deviations are smaller than the experimental uncertainty of the Fermi energy $E_\mathrm{F}$, which primarily rescales the horizontal axes, as represented by the gray error bands.
It is remarkable that already at $T=0.2\,T_\mathrm{F}$ thermal effects mask the inherent differences between both models, that become apparent at lower temperatures (Appendix~\ref{appendix:theory}).

\begin{figure}
    \centering
    \includegraphics[width=1\linewidth]{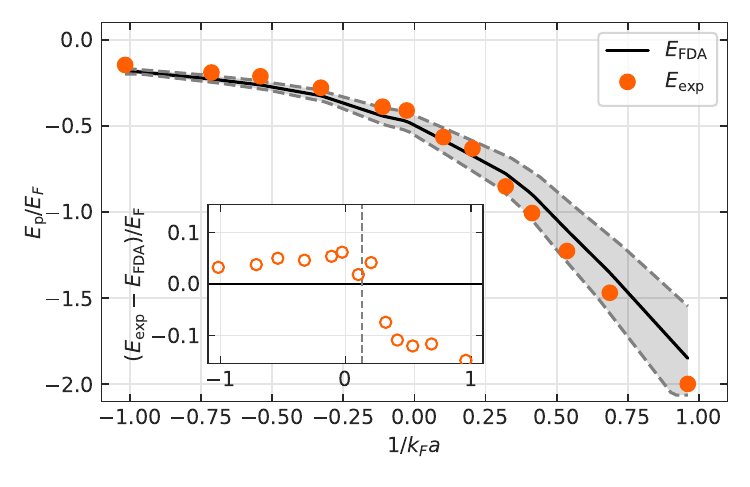}
    \caption{%
    Comparison between the fitted peak positions of the measured ejection spectra ($E_\mathrm{exp}$, markers) and the FDA prediction ($E_\mathrm{FDA}$, solid line).
    The measured Fermi energy $E_\mathrm{F}$ acts as a common scaling factor across all measured spectra. We therefore vary the $E_\mathrm{F}$ within one standard deviation of the experimentally determined value and plot the resulting family of curves as a gray error band and both limiting cases of the FDA prediction as gray dashed lines.
    The inset displays the deviations $E_\mathrm{exp} - E_\mathrm{FDA}$ (open markers). The vertical dashed line indicates the polaron-to-molaron crossing predicted by the zero-temperature mass-gap theory.}
    \label{fig:ej_peaks}
\end{figure}

Upon closer inspection of the ejection spectra, the measured peak positions exhibit small %
deviations from the theory predictions. To quantify these deviations, we extract the peak positions using a least-squares fit of a skewed Gaussian on the experimental data as well as on the FDA theory prediction and summarize the results in Fig.~\ref{fig:ej_peaks}. We find a systematic behavior as a function of interaction strength. While for attractive interactions, the measured peak lies slightly above the energy of the FDA prediction, for repulsive interactions, it lies below. This is highlighted by the inset, where the difference between the experimental data and the predictions is shown. The sharp change in this difference appears close to the predicted polaron-to-molaron crossing calculated by the mass-gap theory at zero temperature (dashed gray line)~\cite{Ramos2026_MassGapFDA}.
Because the FDA treats the impurity as infinitely heavy, it does not distinguish between the polaron and the molaron. The observed deviation may therefore signal that the polaron--molaron crossover can be resolved under our experimental conditions. Further analysis presented in Appendix~\ref{appendix:ejection_peak_position}, also including comparisons with Chevy and mass-gap predictions, supports this interpretation.

\section{Temperature dependence of the heavy Fermi polaron} \label{sec:boiling}
We next investigate the temperature dependence of the heavy Fermi polaron using ejection spectroscopy at unitarity, $1/(k_\mathrm{F}a)=0$. We vary the final $T/T_\mathrm{F}$ by making slight adjustments to the evaporation sequence, as detailed in Appendix~\ref{appendix:methods_temp_tuning}.

\begin{figure}
    \centering
    \includegraphics[width=0.93\linewidth]{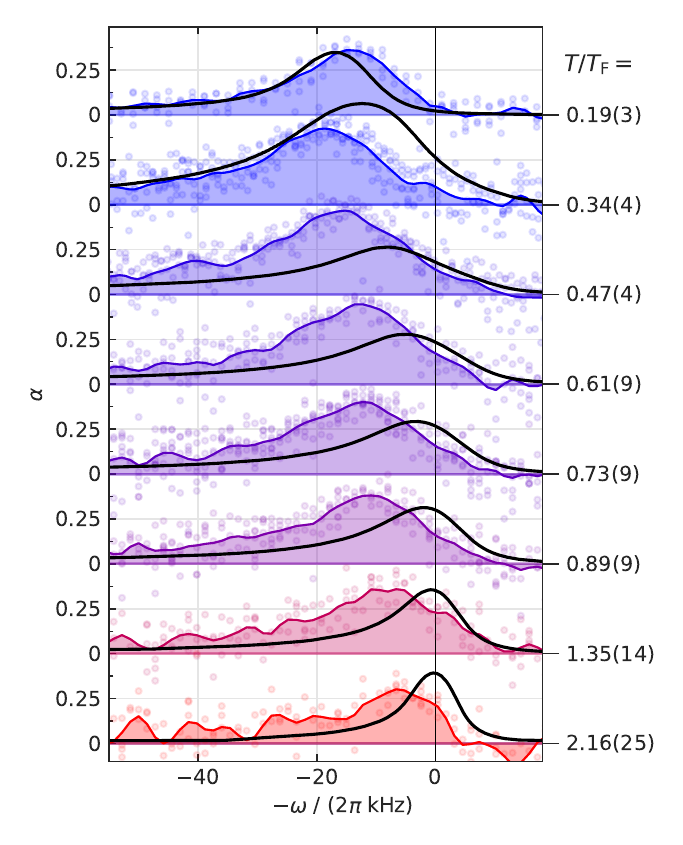}
    \caption{Temperature dependence of the ejection spectrum at unitarity, $1/(k_\mathrm{F}a)=0$. We show the ejection spectra as a function of absolute frequencies for different degrees of degeneracy $T/T_\mathrm{F}$ (right-hand side). Each colored marker represents a single measurement, and the colored lines are their rolling mean with Gaussian weighting. The findings are compared to FDA theory predictions (solid line). Analogous to the predictions in Fig.~\ref{fig:injectioin_ejection} the finite pulse length and the heuristic saturation function are considered as described in Sec.~\ref{sec:extraction}.}
    \label{fig:boiling}
\end{figure}

The resulting transferred fractions are shown in Fig.~\ref{fig:boiling} and compared to predictions from the FDA (black solid lines). Predictions calculated from the Chevy ansatz are shown in Appendix~\ref{appendix:methods_temp_tuning}, where we find that for all temperatures $T/T_\mathrm{F}\gtrsim0.2$, the two theoretical predictions are essentially identical.
We apply the same saturation procedure on the theory predictions as described in Sec.~\ref{sec:extraction}. Note that for the data at higher temperatures, this leads to significantly larger corrections compared to Fig.~\ref{fig:injectioin_ejection}.
The mismatch at the polaron peak between the predicted amplitudes and the observations showcases the limitations of the treatment in Sec.~\ref{sec:extraction} for too large drive strengths. %

The overall structure of the ejection spectra remains largely unchanged as the temperature is increased. Although the theory approximately captures the shape and size of the measured spectra, the peak positions show discrepancies between theory and experiment (a quantitative analysis can be found in Appendix~\ref{appendix:methods_temp_tuning}). 
As expected, the peak positions of both theory and experiment approach the bare Cs transition ($\omega =0$) as the temperature is increased. %
However, while the FDA predicts an essentially vanishing shift for $T/T_\mathrm{F}\gtrsim1$, the experimentally determined spectra exhibit a sizable shift for all measurements.

A mismatch between measured and calculated ejection peak positions has also been observed in the equal-mass case \cite{Yan2019_Boiling}. There, however, the behavior is systematically different: The polaron shift is well described by Chevy-type calculations up to $T/T_\mathrm{F} \approx 0.75$, where it suddenly jumps to zero --- a feature that is not captured by any existing theoretical model \cite{Hu2022_Fermi, Tajima2019_Thermal}. 
Note that in Ref.~\cite{Yan2019_Boiling}, $T/T_\mathrm{F}$ was primarily tuned by varying $T$, whereas in our experiment it is predominantly controlled through $T_\mathrm{F}$ (Appendix~\ref{appendix:methods_temp_tuning}). 
Another important distinction between our work and the equal-mass case is that the energy splitting between polaron and molaron at unitarity is very different. Owing to the small splitting at our mass ratio, we expect that the molaron acquires a significant thermal population already at our lowest investigated degree of degeneracy. In the equal-mass case, by contrast, a significant molaron population is expected only at temperatures around the observed jump, \textit{cf.}~Ref.~\cite{Ness2020_Observation}.  
Nevertheless, our observations, together with those of \cite{Yan2019_Boiling}, remain only partially understood. This calls for theoretical models that accurately capture the full many-body problem, including the molaron at finite $T/T_\mathrm{F}$ and, potentially, few-body phenomena that introduce strong three-body correlations.

\section{Conclusion}
\label{sec:Conclusion}
In summary, we have presented a comprehensive comparison between injection and ejection spectroscopy of a heavy Fermi polaron. As a preliminary step, we demonstrated that the spectral function $I$ can be extracted from the measured transferred fraction $\alpha$ also slightly above the regime of validity of %
linear response theory, by systematically investigating the system response over a broad range of interaction strengths and for both spectroscopy methods. Furthermore, we observed relaxation of the system to its thermal equilibrium state.

Through a detailed comparison with several theoretical approaches, we benchmarked different descriptions of the heavy Fermi polaron against our experimental data. We find that both static and mobile impurity models reproduce our measurements within experimental uncertainties, provided that finite-temperature effects at $T/T_F=0.19(3)$ are taken into account. This agreement is somewhat surprising because the mobile-impurity model (Chevy ansatz) neglects higher-order particle--hole excitations, which are known to contribute to the system, while the static-impurity model (FDA) neglects the finite mobility of the Fermi polaron. While the theoretical predictions agree well with the injection spectra, small discrepancies appear in the peak position extracted from the ejection spectra. These deviations %
might indicate the polaron-to-molaron crossover as already observed for equal mass systems \cite{Ness2020_Observation}, which is a sign of the remaining mobility of the impurity. 
Additionally, we investigate the behavior of the heavy Fermi polaron at increasing $T/T_\mathrm{F}$. Besides the generally expected behavior, we observe deviations from the predicted polaron shift.

Further differentiation between the model predictions would require substantially lower reduced temperatures $T/T_\mathrm{F}$, which are experimentally challenging to achieve in ultracold-atom systems \cite{Karpov2026_Isothermal}. Solid-state experiments, such as those based on transition-metal dichalcogenides (TMDs), may therefore provide important complementary insights \cite{Massignan2026_Polarons}. 

\FloatBarrier

\section{Acknowledgments}
We thank R.~Grimm, C.~Baroni, and E.~Dobler for technical discussions. This work is funded by the Deutsche Forschungsgemeinschaft DFG (German Research Foundation) under Project-ID 273811115 – SFB 1225 ISOQUANT, and the Heidelberg Excellence Cluster STRUCTURES (EXC 2181/1 - 390900948). Support by the Heidelberg Center for Quantum Dynamics is gratefully acknowledged. M.R. and T.K. acknowledge support by the International Max Planck Research School for Quantum Dynamics in Physics, Chemistry and Biology (IMPRS-QD). M.R. acknowledges financial support from the German Academic Exchange Service (DAAD).

\appendix

\section{Extended spectroscopy data} \label{appendix:all_data}
\begin{figure}[b]
    \centering
    \includegraphics[width=1\linewidth]{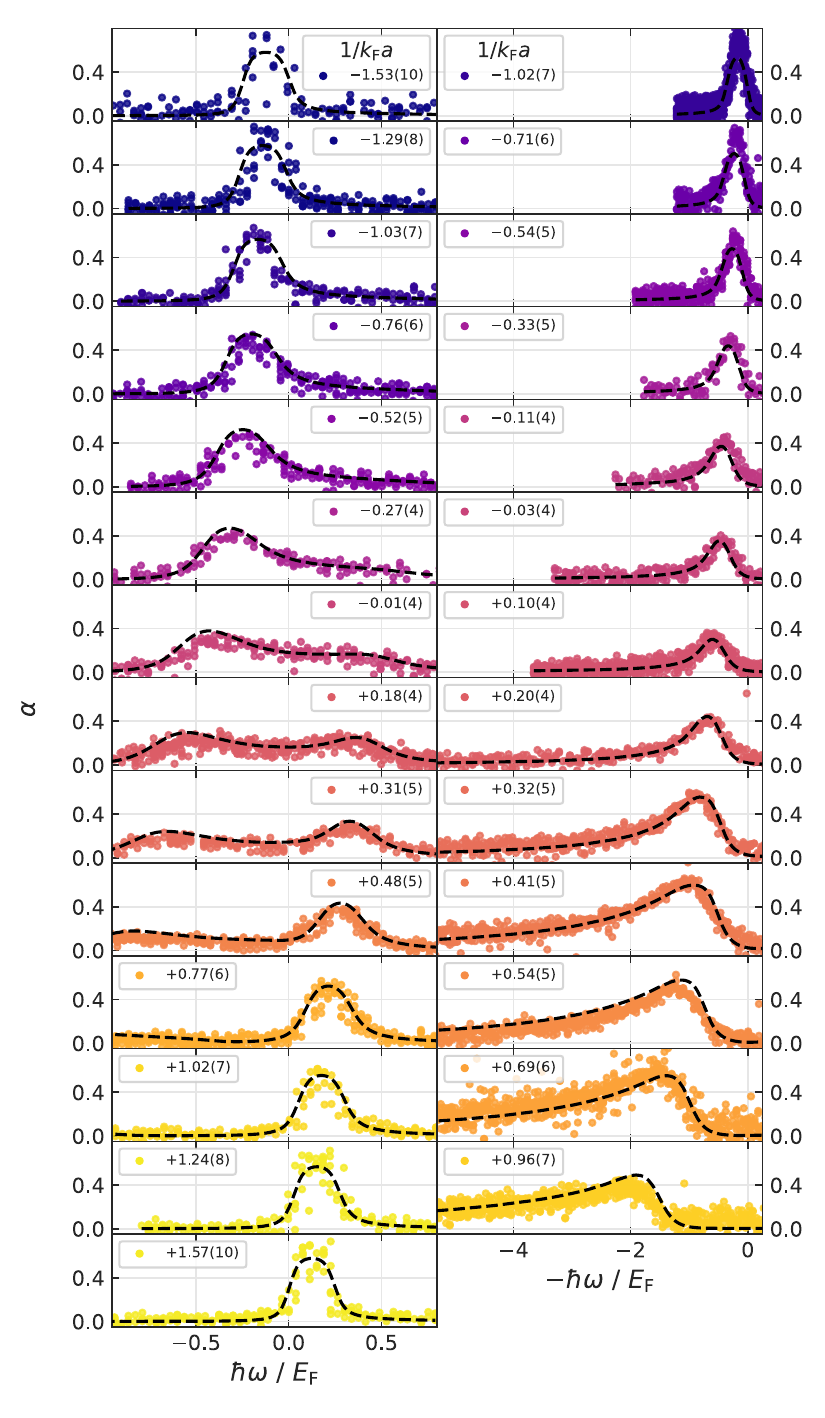}
    \caption{
    Extended data of Fig.~\ref{fig:injectioin_ejection} with all recorded injection (left column) and ejection (right column) spectra.
    As in Fig.~\ref{fig:injectioin_ejection}, each marker corresponds to a single experimental realization. The measured spectra are compared with FDA predictions at $T=0.2\,T_F$ (dashed lines).
    }
    \label{fig:all_data}
\end{figure}

We present all the recorded spectroscopy data for injection and ejection in Fig.~\ref{fig:all_data}. 
The injection (ejection) spectra are recorded with a pulse length $\tau = \SI{372}{\micro \second}$ ($\tau = \SI{230}{\micro \second}$), which corresponds to a spectral resolution with a full width at half maximum (FWHM) of $0.14 E_\mathrm{F}$ ($0.22 E_\mathrm{F}$).

We find remarkable agreement for all interaction strengths with the FDA predictions at the experimental temperature. As in Fig.~\ref{fig:injectioin_ejection} in the main text, the predictions account for the finite probe duration through Eq.~\eqref{eq:trans_frac} and incorporate the heuristic saturation function (inverse of Eq.~\eqref{eq:cor_fct}), but do not contain any free parameter.

\section{Details of desaturation}
\label{appendix:saturation_correction}

The parameters for the heuristic desaturation function in  Eq.~\eqref{eq:cor_fct} are obtained by a fit to the experimental data and are found to be $C_0 = 0.615(8)$ ($C_0 = 0.64(1)$) and $C_1 = 1.96(6)$ ($C_1 = 1.74(6)$) for injection  (ejection).

\begin{figure}
    \centering
    \includegraphics[width=1\linewidth]{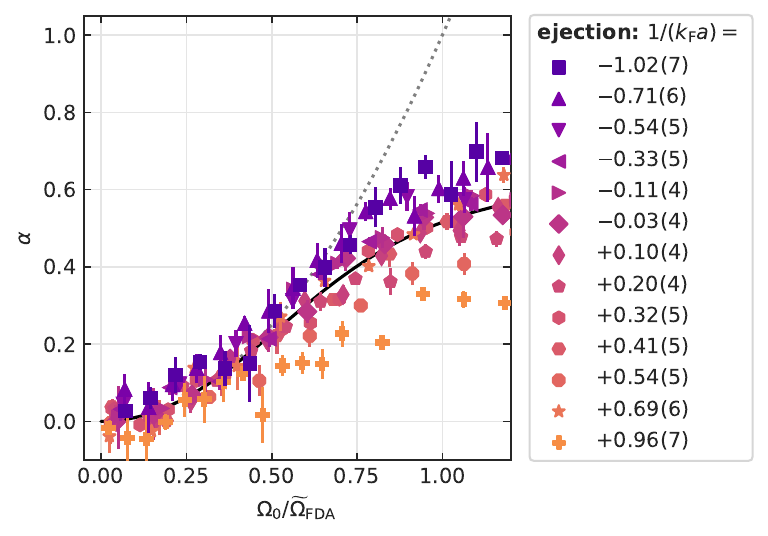}
    \caption{Extended data figure to Fig.~\ref{fig:linres} showing the ejection spectroscopy response for all recorded scattering lengths at $T/T_\mathrm{F}=\num{0.19(3)}$ as a function of the rescaled drive strength.
    Each data point shows the mean and standard deviation of several measurements.
    The heuristic saturation function is shown as a black line, while the gray dotted line displays the predicted quadratic dependence.
    }
    \label{fig:linres_ej_addition}
\end{figure}

In addition to the data provided in the main text in Fig.~\ref{fig:linres} we also show the ejection response for additional values of the interaction parameter in Fig.~\ref{fig:linres_ej_addition}. Note that for the ejection spectra we observe a small transferred fraction even without any spectroscopy pulse. We interpret this as an offset and consequently remove it from the ejection data.

\section{Finite impurity cloud-size effects}
\label{appendix:finite_cloud_size}
\begin{figure}
    \centering
    \includegraphics[width=1\linewidth]{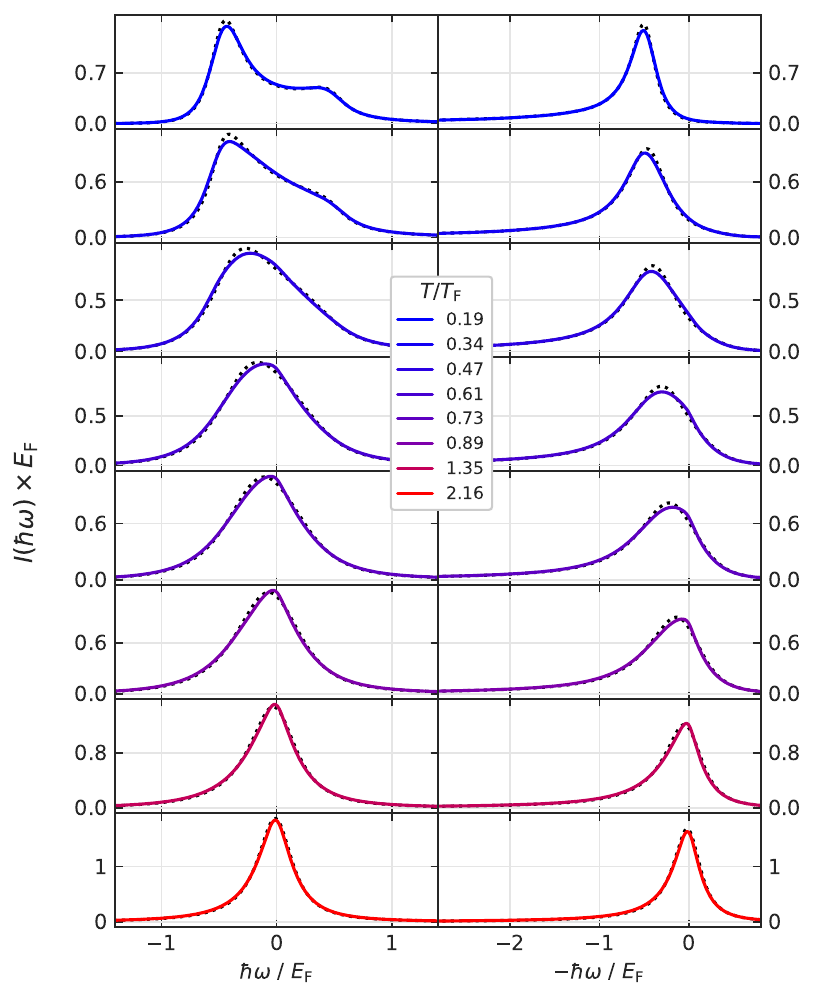}
    \caption{Finite impurity cloud-size effects at unitary interactions for several reduced temperatures (legend). All spectra are calculated using FDA. The colored lines provide a weighted average over several densities of Li sampled by the Cs impurities. In contrast, the black dashed lines do not include this averaging and therefore assume a constant fermion density across all impurities.}
    \label{fig:trap_avg_heating}
\end{figure}

The Cs cloud probes an almost homogeneous density of the Li Fermi sea. In this section we test the approximation of a constant fermionic density across the impurity cloud.
To this end, we use the FDA to compare predictions using the constant fermionic density quoted in the main text with a model that accounts for its spatial dependence. To model the spectroscopic response due to a varying fermionic density, we average over all contributions along the gravity direction and weight the results with the relative impurity density. The resulting spectra are shown in Fig.~\ref{fig:trap_avg_heating}. We find that the averaged spectral functions are almost indistinguishable from the ones that do not consider the finite impurity cloud size, justifying the approximation made in the main text.
This remains true also for higher temperatures, where the cloud sizes change.

\section{Quantitative analysis of the ejection spectra}
\label{appendix:ejection_peak_position}
In this section we present a quantitative analysis of the ejection spectra peak positions and their comparison to different theoretical models.
\paragraph*{Peak extraction methods.}
To assess possible systematic effects, we compare three methods for extracting peak positions from the experimental and theoretical data: fitting a skewed Gaussian function, fitting an exponentially modified Gaussian function, and identifying the maximum directly. 
For the theoretical data, we extracted the peak position either directly from the spectral function or after applying the experimental broadening and desaturation described in the main text. Systematic effects associated with the extraction procedure cancel when differences between two theoretical models are evaluated using the same procedure. The numerical differences between extraction routines are small and, importantly, do not affect the systematic behavior. Accordingly, we show only peak positions obtained by fitting a skewed Gaussian function in the main text and below.

\begin{figure}
    \centering
    \includegraphics[width=1\linewidth]{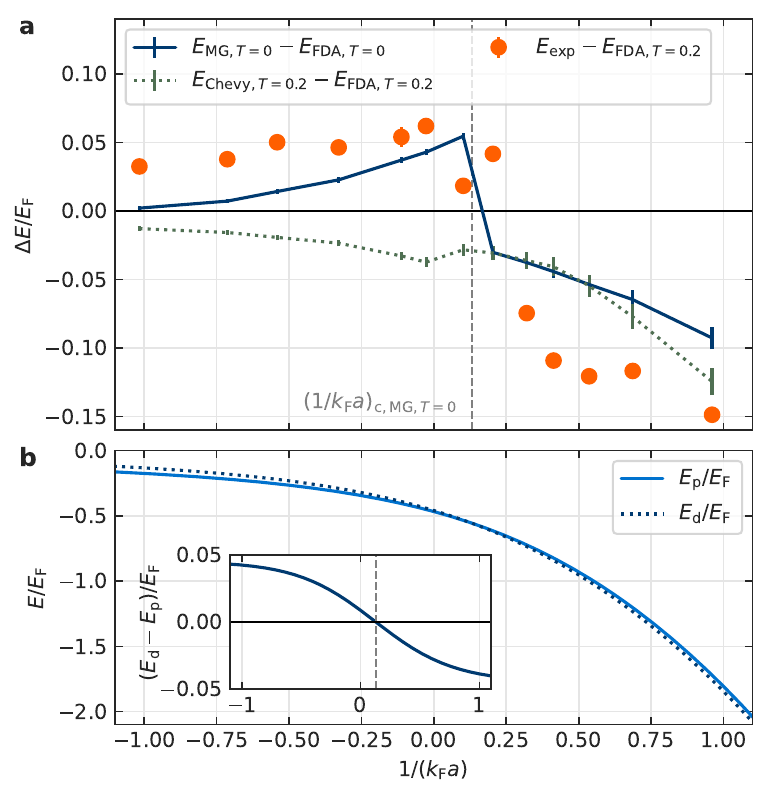}
    \caption{
    \textbf{a}: Peak energy deviations $\Delta E$ from FDA prediction in the ejection spectra. 
    We show deviations $E_\mathrm{exp} - E_\mathrm{FDA,\,T=0.2}$ (orange markers) as in the inset of Fig.~\ref{fig:ej_peaks} in the main text. Additionally, the difference of the Chevy ansatz prediction and the FDA theory at $T=0.2 T_\mathrm{F}$ is shown (dotted line). Furthermore, we show the difference between the mass-gap theory and the FDA theory at $T=0$ (solid blue line). 
    The vertical dashed line indicates the polaron-to-molaron crossing predicted by the zero temperature mass-gap theory.    
    \textbf{b}: Attractive-polaron $E_\mathrm{p}$ and dressed-dimer $E_\mathrm{d}$ energies calculated with the mass-gap model at zero temperature. The inset shows the difference between these two energies, where the zero-crossing marks the polaron-to-molaron crossing (dashed line).
    }
    \label{fig:ej_peaks_alltheory}
\end{figure}

\paragraph*{Further analysis of the peak position difference.}
To further characterize the sharp change near the polaron--molaron crossing observed in Fig.~\ref{fig:ej_peaks}, we examine additional theoretical predictions. As in the main text, we use the FDA theory as a reference. We first compare the peak positions predicted by the Chevy ansatz at the experimental temperature, $E_{\mathrm{Chevy},\,T=0.2}$, with the experimental peak positions and show $E_{\mathrm{Chevy},\,T=0.2}-E_{\mathrm{FDA},\,T=0.2}$ as a dotted line in Fig.~\ref{fig:ej_peaks_alltheory}a. While the Chevy ansatz predictions capture the measured peak positions slightly better than the FDA model for positive interaction parameters, it still does not predict a sharp change.
We note that the finite-temperature Chevy ansatz used throughout this work is restricted to one particle-hole excitation and therefore captures only the bare dimer state \cite{Parish2025_Fermi}. %
We also compare the experimental results to mass-gap calculations. Because the mass-gap theory is calculated at zero temperature in this work, we make the comparison to the FDA theory at zero temperature. The solid blue line shows $E_{\mathrm{MG},\,T=0} - E_{\mathrm{FDA},\,T=0}$.
Overall, we find good agreement across the full interaction range, including the sharp change near unitarity. The presented mass-gap model includes the dressed dimer state.

This analysis supports the interpretation that the experimental data might contain signatures of the polaron-molaron crossing. Moreover, it points out that especially for the ejection spectra, an accurate description of the dimer state is essential for reproducing the measurements, even for a mass ratio of 22 at finite temperature.

Interestingly, within the zero-temperature mass-gap theory, the predicted energy separation between the polaron and dressed-dimer states remains below $0.05\;E_\mathrm{F}$ throughout the experimentally probed interaction range, as shown in Fig.~\ref{fig:ej_peaks_alltheory}b. Since this is smaller than the thermal energy in the experiment, both states are expected to be thermally populated for all interaction strengths.

\section{The heavy Fermi polaron at higher temperatures} \label{appendix:methods_temp_tuning}
\begin{figure}
    \centering
    \includegraphics[width=1\linewidth]{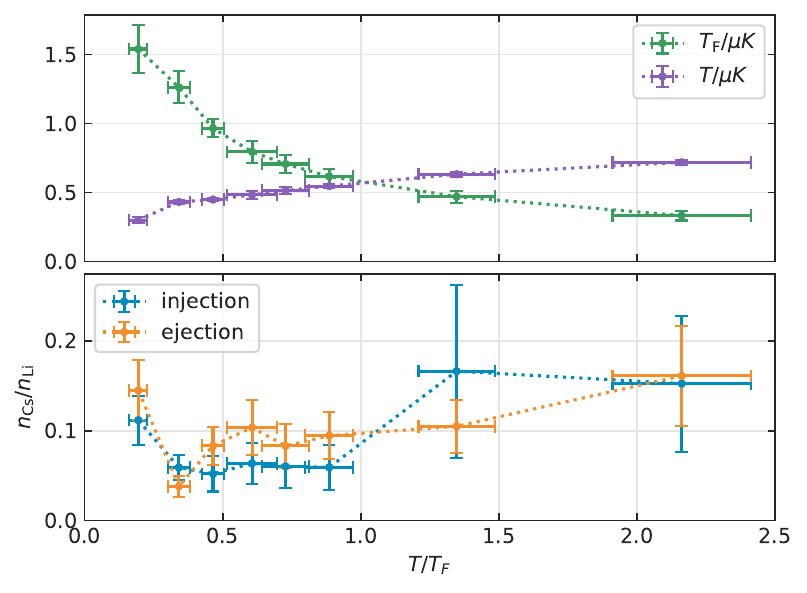}
    \caption{Sample properties as a function of the reduced temperature. The upper panel shows the absolute temperature and the Fermi temperature of the \Li Fermi sea. %
    The sample temperature is measured after sympathetic cooling in the time of flight expansion of the impurity cloud, which - together with the atom numbers and the trap parameters - allows to calculate the density as described in \cite{KromRautenberg2026_exp}. The error bars show the standard deviation of the measured temperatures, which are obtained as detailed in \cite{KromRautenberg2026_exp} .
    The lower panel shows the ratio of the peak impurity density to the peak bath density versus temperature. To obtain the densities, we combine the measured temperatures and atom numbers with the known trap geometry \cite{KromRautenberg2026_exp} and calculate the peak densities assuming a harmonic trap. Uncertainties are propagated from the measured quantities using standard error propagation, and the error bars represent one standard deviation. }
    \label{fig:heating_statistics}
\end{figure}

\paragraph*{Sample properties.}
The reduction of the degree of degeneracy is mainly achieved by artificially creating losses in the Li evaporation. The details of the sample preparation are given in \cite{KromRautenberg2026_exp}, but in short, both atomic species are prepared in two spatially separated optical dipole traps, which are subsequently overlapped to create the mixture. Decreasing the trap depth of Li during this process results in significant losses while leaving the remaining sample preparation and also the final trap parameters unchanged. This reduces the final \Li atom number down to $\sim \num{2e4}$ and consequently 
reduces the fermion density from \SI{4.0(7)e12}{cm^{-3}} to \SI{4.0(6)e11}{cm^{-3}}, which affects the Fermi temperature, as shown in the upper panel of Fig.~\ref{fig:heating_statistics}. Additionally, the modified overlap procedure slightly heats the sample. Combined with the reduced heat capacity of the Fermi sea, this results in a higher sample temperature after sympathetic cooling. Since the Cs cloud expands at higher temperatures and we slightly reduce the Cs atom number, the density ratio between Li and Cs remains approximately constant throughout this process, thereby justifying the impurity treatment, as shown in the lower panel of  Fig.~\ref{fig:heating_statistics}.

\begin{figure}
    \centering
    \includegraphics[width=1\linewidth]{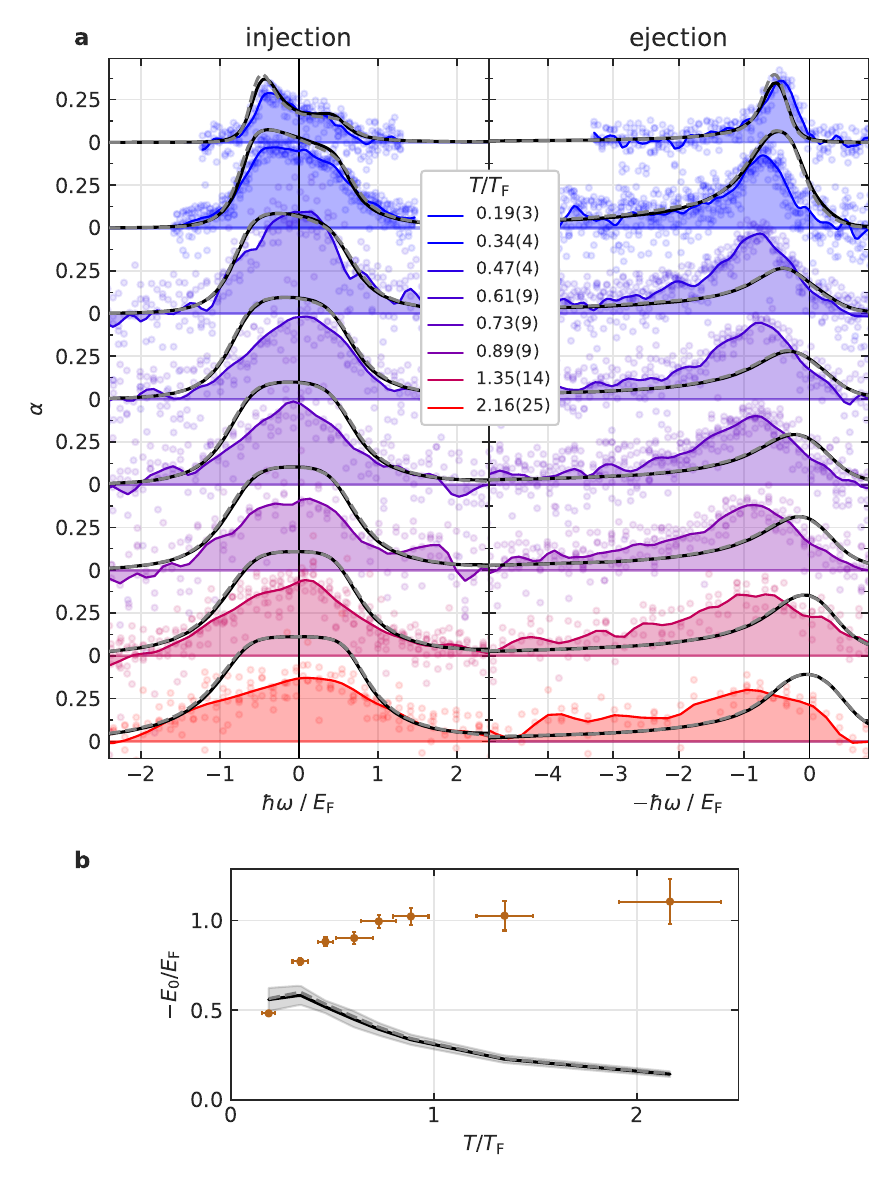}
    \caption{
    Temperature dependence of the heavy Fermi polaron at unitarity, $1/(k_\mathrm{F}a)=0$. In (\textbf{a}) we show the injection (left) and ejection (right) spectra for different degrees of degeneracy $T/T_\mathrm{F}$ (legend). The colored markers show the individual data points and the colored lines their rolling mean with Gaussian weighting. The findings are compared to theory predictions. We compare the ejection peak position (\textbf{b}) to the predictions with error bands considering the experimental uncertainties. Note that both the FDA theory (solid line) and the Chevy ansatz predictions (gray dashed lines) are shown throughout, although they can hardly be distinguished at the resolution set by the line size. Analogous to the predictions in Fig.~\ref{fig:injectioin_ejection} the finite pulse length and the heuristic saturation function are considered as described in Sec.~\ref{sec:extraction}.
    }
    \label{fig:ej_peak_EF_all}
\end{figure}

\paragraph*{The injection and ejection spectra.}
The experimental data points presented  in Fig.~\ref{fig:boiling} in the main text are shown in absolute units. By contrast, the results discussed here,  shown in Fig.~\ref{fig:ej_peak_EF_all}, are presented in units of the Fermi energy. Additionally, we show the temperature dependence of the injection spectra at unitarity.

For injection we observe that at increasing temperatures the inherent structure of the spectrum vanishes and only a broad peak without any shift remains. This observation is in agreement with the predictions. Note that the  flat-top shape of the predicted spectra showcases the limitations of the treatment in Sec.~\ref{sec:extraction} for too large drive strengths.

Showing the identical data and predictions for ejection in units of the Fermi energy makes their discrepancy even more visible. To further illustrate this, the peak positions are shown in Fig.~\ref{fig:ej_peak_EF_all}b.
Instead of a reduction of the peak position, it remains constant for higher temperatures.

\section{Theory}
\label{appendix:theory}
\begin{figure}
    \centering
    \includegraphics[width=1\linewidth]{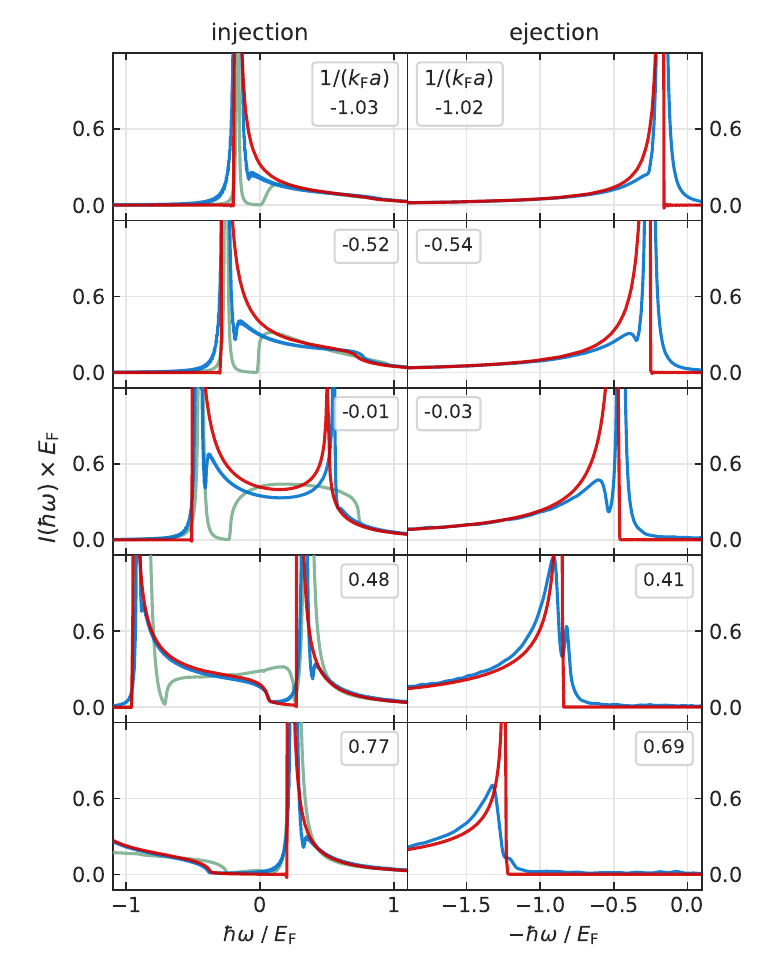}
    \caption{Zero-temperature predictions for the injection (left column) and ejection (right column) spectra.
    The predictions from the FDA (red), mass-gap (blue), and Chevy ansatz (green) are compared.
    For computational convenience, the mass-gap ejection spectra are broadened. The zero-temperature Chevy-ansatz ejection spectra are omitted because they are difficult to obtain numerically.
    }
    \label{fig:theories_zeroT}
\end{figure}

In order to compare the experimental data with theory predictions, we have employed three different approaches: the functional determinant approach (FDA), the variational Chevy ansatz, and the mass-gap theory. In the following, we set $\hbar=k_B=1$.
The results for $T=0$ are shown in Fig.~\ref{fig:theories_zeroT}.

\subsection{FDA}
\label{appendix:FDA}
For an infinitely heavy impurity, the bath fermions experience a static local scattering potential, reducing the Hamiltonian to a quadratic form in the bath operators,
\begin{align} \label{eq:static-Hamiltonian}
    \hat{H}_{\rm f} = \sum_{\mathbf{k}} \epsilon_{\mathbf{k}}\hat{c}^{\dagger}_{\mathbf{k}}\hat{c}_{\mathbf{k}} + \frac{g}{\mathcal{V}}\sum_{\mathbf{k},\mathbf{k}'}\hat{c}^{\dagger}_{\mathbf{k}}\hat{c}_{\mathbf{k}'} \,,
\end{align}
with $\epsilon_{\mathbf{k}} = \mathbf{k}^2/(2m)$ and a bare coupling $g$ connected to the two-body scattering length $a$,
\begin{align} %
    \frac{1}{g} = \frac{m}{2\pi a} - \frac{1}{\mathcal{V}}\sum_{\mathbf{k}}\frac{2m}{k^2} \,.
\end{align}
The non-interacting Hamiltonian $\hat{H}_{\rm i}$ is obtained by setting $g=0$. Because both Hamiltonians are quadratic, the full many-body dynamics is fixed by the corresponding single-particle Hamiltonians $\hat{h}_{\rm i}$ and $\hat{h}_{\rm f}$, and the many-body overlap follows from a determinant in the single-particle Hilbert space \cite{Levitov1993,Klich2003,Abanin2005},
\begin{align} \label{eq:FDA-determinant}
    S(t) = \left\langle e^{i\hat{H}_{\rm i}t}e^{-i\hat{H}_{\rm f}t}\right\rangle
    = \det\!\left[1-\hat{n}+\hat{n}\,e^{i\hat{h}_{\rm i}t}e^{-i\hat{h}_{\rm f}t}\right] \,.
\end{align}
Here $\hat{n} = [e^{\beta(\hat{h}_{\rm i}-\mu)}+1]^{-1}$ is the single-particle density matrix of the initial state, so that Eq.~\eqref{eq:FDA-determinant} holds at arbitrary temperature $T=1/\beta$ \cite{Knap2012_TimeDependent,Schmidt2018_Universal}. The determinant resums particle-hole excitations to all orders and therefore contains the Anderson orthogonality catastrophe \cite{Anderson1967_Infrared,Nozieres1969_Singularities}. The radio-frequency response is the Fourier transform of the overlap,
\begin{align} \label{eq:FDA-spectrum}
    I(\omega) = \frac{1}{\pi}\,\mathrm{Re}\int_0^{\infty}\!dt\; e^{i\omega t}\,S(t) \,.
\end{align}
Injection and ejection spectra differ in the assignment of the two Hamiltonians and, crucially, in the state the bath is prepared in. For injection, the impurity is initially non-interacting and the bath is an unperturbed Fermi sea: $\hat{h}_{\rm i}=\hat{h}_0$, $\hat{h}_{\rm f}=\hat{h}_0+\hat{V}$, and $\hat{n}$ is the Fermi-Dirac distribution of the free dispersion. For ejection, the impurity is initially interacting and the bath is dressed around it: $\hat{h}_{\rm i}=\hat{h}_0+\hat{V}$, $\hat{h}_{\rm f}=\hat{h}_0$, and $\hat{n}$ is built from the eigenstates of $\hat{h}_0+\hat{V}$.

\subsection{Chevy ansatz}
The Chevy ansatz truncates the impurity wave function at one particle-hole excitation and is equivalent to a non-self-consistent $T$-matrix approach \cite{Chevy2006_Universal,Combescot2007_Normal},
\begin{align} \label{eq:chevy-ansatz}
    |\Psi_{\mathbf{p}}\rangle = \alpha_0\, \hat{d}^{\dagger}_{\mathbf{p}}|\mathrm{FS}\rangle
    + \sum_{\substack{|\mathbf{q}|<k_F \\ |\mathbf{k}|>k_F}} \alpha_{\mathbf{k}\mathbf{q}}\;
    \hat{d}^{\dagger}_{\mathbf{p}-\mathbf{k}+\mathbf{q}}\,\hat{c}^{\dagger}_{\mathbf{k}}\hat{c}_{\mathbf{q}}|\mathrm{FS}\rangle \,,
\end{align}
where $\hat{d}^{\dagger}_{\mathbf{p}}$ creates an impurity of momentum $\mathbf{p}$. Minimizing $\langle\Psi|\hat{\cal H}-E|\Psi\rangle$ with respect to $\alpha_0$ and $\alpha_{\mathbf{kq}}$ reproduces the ladder (non-selfconsistent $T$-matrix) self-energy \cite{Combescot2007_Normal,Punk2009_Polarontomolecule,Massignan2014_Polarons}. In this form, the approach generalizes to finite temperature by replacing the sharp Fermi sea with thermal occupations $n_{\mathbf{k}}=[e^{\beta(\epsilon_{\mathbf{k}}-\mu)}+1]^{-1}$. The $T$-matrix reads
\begin{align} \label{eq:Tmatrix}
    T^{-1}(\mathbf{P},\Omega) = \frac{m_r}{2\pi a}
    + \frac{1}{\mathcal{V}}\sum_{\mathbf{k}}\left[\frac{1-n_{\mathbf{k}}}{\epsilon_{\mathbf{k}}+\epsilon^{I}_{\mathbf{P}-\mathbf{k}}-\Omega-i0^{+}} - \frac{2m_r}{k^2}\right] \,,
\end{align}
with $\epsilon^{I}_{\mathbf{p}}=\mathbf{p}^2/2M$ and reduced mass $m_r = mM/(m+M)$. The impurity self-energy follows as
\begin{align} \label{eq:selfenergy}
    \Sigma(\mathbf{p},\omega) = \frac{1}{\mathcal{V}}\sum_{\mathbf{k}} n_{\mathbf{k}}\, T(\mathbf{p}+\mathbf{k},\,\omega+\epsilon_{\mathbf{k}}) \,.
\end{align}
The impurity spectral function is
\begin{align} \label{eq:spectral-function}
    A(\mathbf{p},\omega) = -\frac{1}{\pi}\,\mathrm{Im}\,\frac{1}{\omega-\epsilon^{I}_{\mathbf{p}}-\Sigma(\mathbf{p},\omega)+i0^{+}} \,.
\end{align}
Injection transfers a non-interacting impurity of momentum $\mathbf{p}$ and energy $\epsilon^{I}_{\mathbf{p}}$ into the interacting state, so the final-state energy is $\epsilon^{I}_{\mathbf{p}}+\omega$ and \cite{Hu2022_Fermi}
\begin{align} \label{eq:injection-chevy}
    I_{\rm inj}(\omega) = \frac{1}{\mathcal{V}}\sum_{\mathbf{p}} n^{I}_{\mathbf{p}}\;A(\mathbf{p},\,\epsilon^{I}_{\mathbf{p}}+\omega) \,,
\end{align}
with $n^{I}_{\mathbf{p}}$ the thermal momentum distribution of the impurity. Ejection transfers an interacting impurity into the free state, and the response is given by \cite{Punk2007_rf}
\begin{align} \label{eq:ejection-chevy}
    I_{\rm ej}(\omega) = \frac{1}{\mathcal{V}}\sum_{\mathbf{p}} n^{I}_{\mathbf{p}-\omega}\;A(\mathbf{p},\,\epsilon^{I}_{\mathbf{p}}-\omega-\mu_I) \,,
\end{align}
where $\mu_I$ is the impurity chemical potential. For the large mass ratio considered here, the impurity recoil $\epsilon^{I}_{\mathbf{p}}$ is small and both sums are dominated by $\mathbf{p}\approx 0$.

\subsection{Mass-gap theory}
The mass-gap theory describes heavy impurities in a Fermi gas via an effective fermionic Hamiltonian~\cite{Chen2025_MassGap},
\begin{align} \label{eq:quadratic-Hamiltonian}
    \hat{\cal H} =  \sum_{\mathbf{k}} E_{\mathbf{k}} \hat{c}^{\dagger}_{\mathbf{k}}\hat{c}_{\mathbf{k}} + \frac{g}{\mathcal{V}} \sum_{\mathbf{k},\mathbf{k}'} \hat{c}^{\dagger}_{\mathbf{k}}\hat{c}_{\mathbf{k}'} \,,
\end{align}
with a gapped dispersion relation for the bath fermions that accounts for the impurity recoil, at $T=0$,
\begin{align} \label{eq:modified-dispersion}
    E_{\mathbf{k}} =
    \begin{cases}
        \frac{\mathbf{k}^2}{2m} - \frac{\mathbf{k}^2}{2M} & \quad\mathrm{for}\quad |\mathbf{k}|<k_F \,, \\[1ex]
        \frac{\mathbf{k}^2}{2m} + \frac{\mathbf{k}^2}{2M} & \quad\mathrm{for}\quad |\mathbf{k}|>k_F \,.
    \end{cases}
\end{align}
Above the Fermi surface the dispersion reduces to $E_{\mathbf{k}}=\mathbf{k}^2/(2m_r)$, so the two-body scattering problem is reproduced with the correct reduced mass, and $g$ is renormalized accordingly,
\begin{align} %
    \frac{1}{g} = \frac{m_r}{2\pi a} - \frac{1}{\mathcal{V}}\sum_{\mathbf{k}}\frac{2m_r}{k^2} \,.
\end{align}
Since Eq.~\eqref{eq:quadratic-Hamiltonian} remains quadratic in the bath operators, the FDA machinery of Sec.~\ref{appendix:FDA} applies directly. Injection and ejection spectra follow from Eqs.~\eqref{eq:FDA-determinant} and \eqref{eq:FDA-spectrum} with $\epsilon_{\mathbf{k}}\to E_{\mathbf{k}}$ and with $\hat{n}$ constructed from the gapped dispersion. The approach recovers the static FDA for $M\to\infty$. At finite $M$, the recoil gap cuts off the low-energy particle-hole continuum, such that the orthogonality catastrophe is regularized and the spectra acquire a quasiparticle peak of finite weight \cite{Ramos2026_MassGapFDA}. Recently, the mass-gap approach was also extended to finite temperature \cite{Gong2026_FiniteTMassGap}.

\begin{figure}
    \centering
    \includegraphics[width=\linewidth]{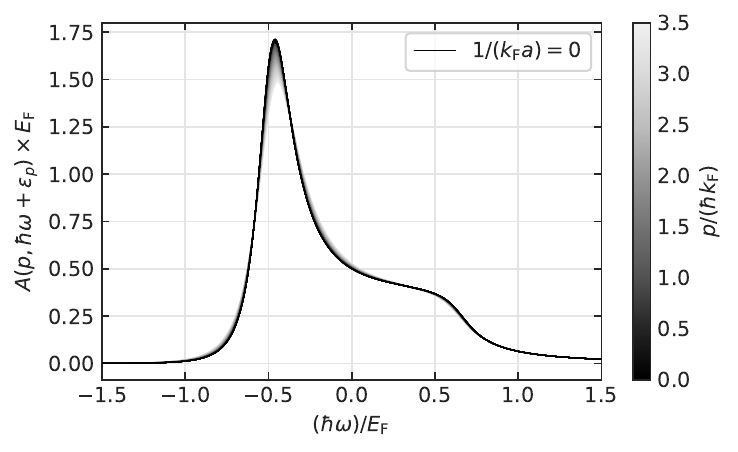}
    \caption{Momentum dependence of the injection spectrum at unitary interactions calculated within the Chevy ansatz at $T/T_\mathrm{F}=0.2$ and $\Mi/\mb \approx 22$. We show the momentum-resolved spectral function $A(\mathbf{p},\hbar \omega+\epsilon_\mathbf{p})$ for different values of $\mathrm{p}$ given by the color  bar. The dispersion is given by
    $\epsilon_\mathbf{p} =  \mathbf{p}^2/(2 \Mi)$. }
    \label{fig:chevy_momentum}
\end{figure}

\section{Role of impurity momentum} \label{appendix:impurity_momentum}
In the main text, we compare injection spectra directly to zero-momentum Chevy ansatz predictions, \textit{i.e.} without performing an average over thermal impurity momenta. To justify this approximation, we first express typical impurity momenta in terms of the bath Fermi momentum and then compare simulations of spectra of impurities at finite momenta to find very little effect, which is expected for very heavy impurities. 

The Cs impurities are thermalized to the surrounding bath at temperature $T$. Since the momentum distribution of the impurities follows a  Maxwell-Boltzmann distribution, the most likely Cs momentum is given by $p_\mathrm{Cs} = \sqrt{2 m_\mathrm{Cs} k_\mathrm{B}T}$.  Together with the Fermi momentum $p_\mathrm{F} = \sqrt{2m_\mathrm{Li} E_\mathrm{F}}$ this yields 
\begin{align}
    \frac{p_\mathrm{Cs}}{ p_\mathrm{F}} &= \sqrt{\frac{m_\mathrm{Cs}}{m_\mathrm{Li}} \frac{T}{T_\mathrm{F}}}= \num{2.05+-0.16} \;.
\end{align}
In Fig.~\ref{fig:chevy_momentum} we compare the injection Fermi polaron spectral function at unitary interactions for different impurity momenta using the Chevy ansatz.
We find no significant change in the spectral function for the thermally populated momenta, justifying our comparison at zero momentum in the main text.

\FloatBarrier

\bibliography{main.bib}%

\end{document}